\documentclass[preprint,11pt,a4paper]{elsarticle}

\usepackage{xcolor}
\usepackage{array}

\usepackage{amssymb}
\usepackage{hyperref}
\usepackage{xr}
\usepackage{comment}
\usepackage[safe]{tipa} 

\usepackage{sectsty}
\sectionfont{\setlength{\parindent}{0pt}}

\newcommand{\kilin}{K\'{\i}L\'{\i}n}

\usepackage{lineno}
\usepackage{caption}
\usepackage{xurl}   %
\biboptions{sort&compress}

\journal{SoftwareX}

\begin{document}
\begin{sloppypar}

\begin{frontmatter}

\title{\kilin{}: An Open Framework for Private AI Assistants}

\author[KAR]{I\textvbaraccent{o}k-u\'{i} Tiunn}
\author[DiSTAP]{Anoop C. Patil}
\author[physUGOT]{Sreekanth K. Manikandan}
\author[KAR]{Joana B. Pereira}
\author[UVIC,IRIS]{Carlo Manzo\corref{cor1}}
\ead{carlo.manzo@uvic.cat}
\author[DiSTAP,physUGOT,SLL]{Giovanni Volpe\corref{cor1}}
\ead{giovanni.volpe@physics.gu.se}

\cortext[cor1]{Corresponding authors.}

\address[KAR]{Department of Clinical Neuroscience, Division of Neuro, Karolinska Institutet, Stockholm, Sweden}
\address[DiSTAP]{Disruptive \& Sustainable Technologies for Agricultural Precision (DiSTAP), Singapore-MIT Alliance for Research and Technology (SMART), Singapore}
\address[physUGOT]{Department of Physics, University of Gothenburg, Gothenburg, Sweden}
\address[UVIC]{Facultat de Ci\`encies, Tecnologia i Enginyeries, Universitat de Vic -- Universitat Central de Catalunya (UVic-UCC), Vic, Spain}
\address[IRIS]{Bioinformatics and Bioimaging, Institut de Recerca i Innovaci\'o en Ci\`encies de la Vida i de la Salut a la Catalunya Central (IRIS-CC), Vic, Spain}
\address[SLL]{Science for Life Laboratory, Department of Physics, University of Gothenburg, Gothenburg, Sweden}

\begin{abstract}
Artificial intelligence (AI) is transforming scientific research, but its growing reliance on commercial cloud services raises concerns about data privacy, reproducibility, transparency, and user control.
Here, we introduce \kilin{}, an open-source framework for building private AI assistants.
\kilin{} can run entirely offline on the researcher's computer. 
Researchers can select language models, define project types, and develop specialized tools according to their needs and preferences.
Answers include references to user-provided sources, while execution traces record the steps through which they were generated, supporting traceability and reproducibility.
We demonstrate how \kilin{} can be adapted to different scientific tasks through JSON configurations and Python plugin tools by using two project types as examples: one for scientific literature and one for code analysis.
By placing researchers in control of their data, models, and workflows, \kilin{} offers a more private, transparent, and reproducible approach to AI-assisted scientific research.
\end{abstract}


\end{frontmatter}

\section*{Required Metadata}
\label{sec:metadata}

\section*{Current code version}
\label{sec:code_version}

\begin{table}[!h]
\begin{tabular}{|p{.5cm}|p{5.5cm}|p{5.5cm}|}
\hline
\textbf{Nr.} & \textbf{Code metadata description} & \textbf{Please fill in this column} \\
\hline
C1 & Current code version & v0.1.0b3 \\
\hline
C2 & Permanent GitHub link to code/repository used for this code version & \url{https://github.com/DeepTrackAI/KiLin/tree/v0.1.0b3} \\
\hline
C3 & Legal Code License & Apache 2.0 \\
\hline
C4 & Code versioning system used & git \\
\hline
C5 & Software code languages, tools, and services used & Python~3.12; JSON (configuration); HTML, CSS, and JavaScript (graphical interface); Jupyter notebooks (tutorials) \\
\hline
C6 & Compilation requirements, operating environments \& dependencies & macOS, Linux, or Windows; Python 3.12; uv package manager. Core: NumPy, huggingface-hub, pdfminer.six, pypdf, python-docx, olefile. Computation backend: PyTorch and Hugging Face Transformers, or MLX (mlx-lm, mlx-embeddings) on Apple silicon. Graphical interface: PySide6. No network connection required after model download. Installable from PyPI: pip install "kilin[app]"\\
\hline
C7 & If available Link to developer documentation/manual & \url{https://github.com/DeeptrackAI/KiLin/tree/v0.1.0b3/docs} \\
\hline
C8 & Support email for questions & carlo.manzo@uvic.cat \& giovanni.volpe@physics.gu.se \\
\hline
\end{tabular}
\caption{Code metadata (mandatory)}
\label{tab:metadata}
\end{table}

\section{Motivation and significance}

\begin{figure}[t!]
\IfFileExists{fig1_overview.pdf}{\includegraphics[width=\linewidth]{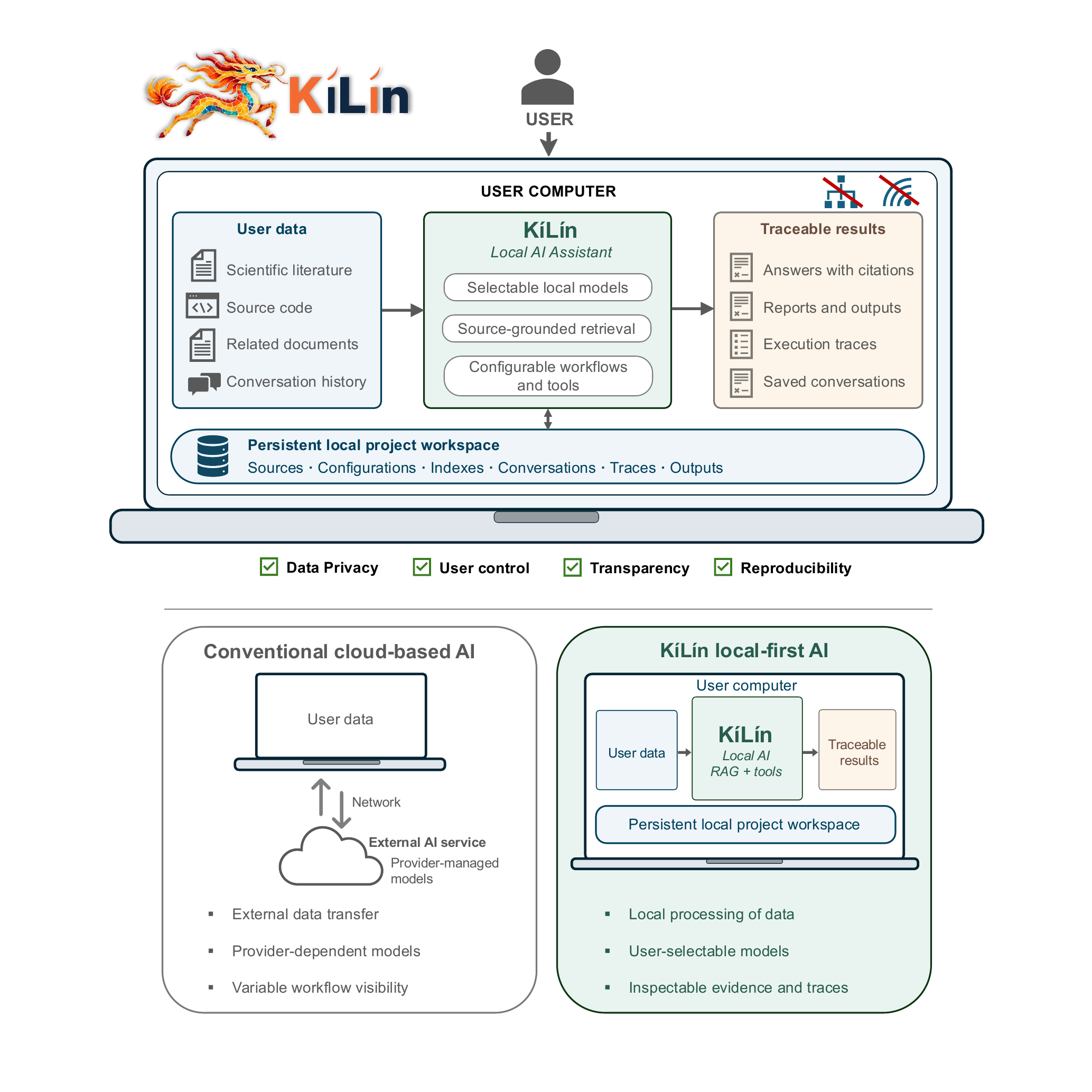}}{}
\caption{
{\bf \kilin{}---local-first framework for reproducible scientific workflows.}
\kilin{} is a local-first, extensible AI framework for scientific and technical work.
It addresses key challenges of generative AI in research by keeping user-supplied code, scientific literature, conversation history, and generated outputs on the user's machine, thereby preserving data privacy and supporting reproducibility.
}
\label{fig1}
\end{figure}

Generative artificial intelligence (AI) is transforming scientific research by offering new ways to explore scientific literature, analyze documents, develop code, and even, more controversially, generate scientific content~\cite{birhane2023science, binz2025llmscience}.
These capabilities rely on large language models (LLMs), often combined with retrieval-augmented generation (RAG)~\cite{lewis2020rag} to access information from specific sources and specialized tools to perform complex tasks.
However, the increasing reliance on cloud-based AI services has been raising important concerns about data privacy~\cite{gdpr2016}, reproducibility~\cite{chen2024behavior, anthropic2026access}, transparency~\cite{walters2023fabrication}, and user control~\cite{spirling2023open, ollion2024dangers, ouyang2025nondeterminism}.
These concerns have been highlighted by recent incidents, including Samsung's restriction of ChatGPT access following the leak of confidential code~\cite{bloomberg2023samsung} and the controversy surrounding OpenAI's AI-generated solution to the Navier--Stokes Millennium Prize Problem~\cite{castelvecchi2026ns, buckmaster2026statement, zhao2026science, openai2026ns, howarth2026could}.
Such concerns are particularly relevant when the ability to verify and reproduce results is crucial, and in research environments where unpublished findings, sensitive data, and intellectual property often need to be protected.

Current cloud-based AI workflows present four major challenges for scientific research.
First, transferring unpublished work, confidential code, or sensitive clinical data to external servers raises concerns about data privacy and protection~\cite{gdpr2016}.
Second, commercial providers frequently update their models or restrict access to previous versions, making it difficult to reproduce previous AI-assisted analyses~\cite{chen2024behavior, anthropic2026access}.
Third, LLMs can generate unsupported claims or fabricated references~\cite{walters2023fabrication}, while the steps leading to these outputs are often difficult to inspect.
Fourth, researchers have limited control over model selection and configuration, restricting their ability to evaluate, compare, and preserve models suited to specific scientific tasks~\cite{spirling2023open, ollion2024dangers, ouyang2025nondeterminism}.
Addressing these challenges requires AI systems that allow researchers to retain control over their data, methods, and results.

Some of these limitations are addressed by several existing tools.
Platforms such as Ollama~\cite{ollama}, GPT4All~\cite{anand2023gpt4all}, PrivateGPT~\cite{privategpt}, AnythingLLM~\cite{anythingllm}, and Open WebUI~\cite{openwebui} support the local execution of language models.
Frameworks such as LangChain~\cite{langchain} and LlamaIndex~\cite{llamaindex} facilitate the development of customized AI applications.
Specialized tools such as PaperQA2~\cite{skarlinski2024paperqa2} and Aider~\cite{aider} address specific tasks involving scientific literature and source code.
However, these solutions often lack a unified mechanism for managing data, models, and execution traces across diverse research tasks and domains.
This fragmentation often requires researchers to combine multiple applications or build custom solutions, increasing complexity and reducing reliability.

To address this gap, we introduce \kilin{} (Fig.~\ref{fig1}), an open-source, local-first Python framework for developing private and customizable AI assistants.
\kilin{} operates locally, keeping scientific literature, source code, conversation history, and generated outputs on the user's computer.
Once the required models have been downloaded, it can operate entirely offline.
Research activities are organized into projects that preserve source materials, model configurations, and execution traces, allowing researchers to identify the evidence supporting each answer and inspect the steps through which it was generated.
Importantly, \kilin{} allows users to select language models, define new workflows, and integrate specialized tools according to their research needs.

In this article, we describe the architecture and functionalities of \kilin{} and demonstrate its application to scientific literature and source-code analysis through two use cases: reference verification and source-code exploration.
By integrating local execution, customizable workflows, and traceable results within a unified framework, \kilin{} provides a foundation for more private, transparent, and reproducible AI-assisted research.
Its design follows the FORCE principles we previously introduced~\cite{tiunn2026braph}: Flexible through diverse project types and tools, Open-source, Reproducible thanks to traces and local execution, Community-oriented, and Easy-to-use thanks to extensive tutorials and user interfaces.
These principles support the development of a community-driven framework that can evolve alongside advances in AI and adapt to the needs of different scientific disciplines.

\section{Software description}\label{sec:software}

\kilin{} is a local-first Python framework for private scientific AI assistants.
The behavior of these assistants is determined by \emph{project types} in JSON files, which define source file extensions, model instructions, intents, and tools.
A \emph{project workspace} stores configuration, sources, indexes, conversation records, traces, and outputs locally.
Registered \emph{tools} perform multi-step or deterministic tasks that a single retrieval-and-generate call cannot handle reliably.
\kilin{} can be extended with new project types and tools.

\subsection{Software architecture}\label{sec:architecture}

\begin{figure}[t!]
\IfFileExists{fig2_architecture.pdf}{\includegraphics[width=\linewidth]{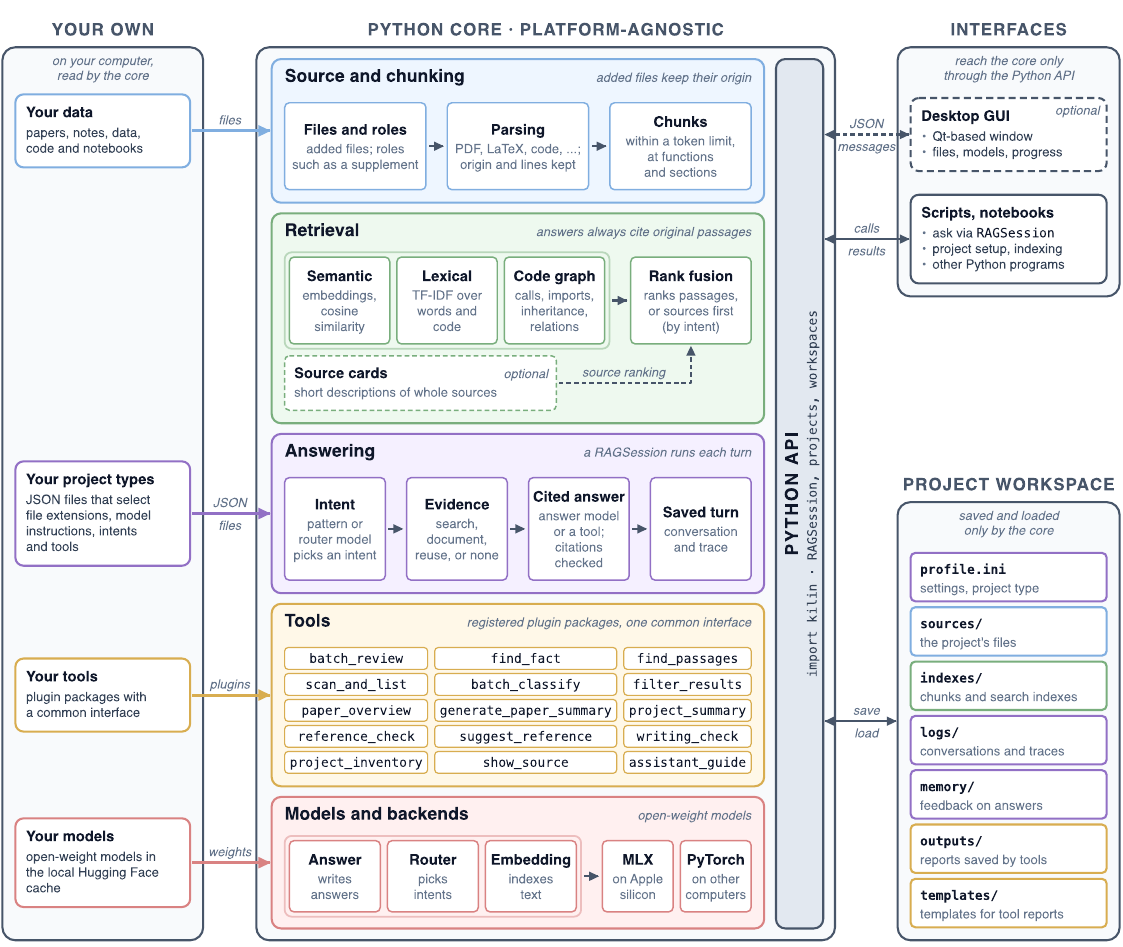}}{}
\caption{
{\bf \kilin{}'s architecture.}
\kilin{}'s core manages project workspaces, source retrieval, and answer generation with an optional desktop graphical user interface (GUI).
It coordinates multiple retrieval channels (semantic, lexical, and code-aware) to ensure that answers are grounded in specific project files.
Registered plugin tools allow \kilin{} to perform specialized tasks, such as structured reporting and validation, which complement standard retrieval-augmented generation.
}
\label{fig2}
\end{figure}

Figure~\ref{fig2} shows \kilin{}'s architecture.
A platform-agnostic Python core manages projects, source handling, retrieval, answering, persistence, and tools; an optional Qt-based GUI communicates with the core through JSON messages.
Each project has a workspace containing configuration files, sources, indexes, conversations, traces, and outputs.

The core is organized into five layers:
\begin{description}

    \item[Source and chunking.]
    Added files (PDF, TXT, DOC/DOCX, Markdown, LaTeX and BibTeX, HTML, JSON, Python, Jupyter notebooks, MATLAB, JavaScript, and R) are parsed while retaining origin metadata.
    Text is split into chunks within a token limit, preserving structural boundaries (functions, classes, document sections) for coherent indexing.
    Metadata allows answers to reference the original source material.
    Sources can also be organized by role and relationship (for example, a supplement attached to its paper).

    \item[Retrieval.]
    \kilin{} builds three chunk indexes: semantic (embeddings, cosine similarity), lexical, and code graph (calls, imports, inheritance, and containment).
    Rankings are combined via reciprocal-rank fusion~\cite{cormack2009rrf}.
    Indexes are saved with source fingerprints, enabling reuse on reopen; only updated files are reprocessed.
    An optional source-card (short model-written descriptions of a source) index assists in selecting retrieved materials.

    \item[Answering.]
    A \texttt{RAGSession} object identifies the \emph{intent} of the request, retrieves evidence, generates an answer (with references as needed), and saves the turn.
    The intent selects the project-type instructions and tools.

    \item[Tools.]
    Tools perform multi-step tasks (e.g., reading a whole document, checking a reference list).
    Registered as plugin packages with a common interface, they keep task logic separate from the \texttt{RAGSession} coordinator.

    \item[Models and backends.]
    \kilin{} loads models from the local Hugging Face cache; the backend is MLX~\cite{mlx} on Apple silicon or PyTorch/Transformers~\cite{paszke2019pytorch, wolf2020transformers} elsewhere.

\end{description}

\subsection{Software functionalities}\label{sec:functionalities}

The key functionalities of \kilin{} are its answering pipeline, built-in tools, and trace persistence.
Routing, retrieval, generation, and tool selection are configured in project-type and per-project files.
Diagnostic traces record every step, providing an auditable record.

\subsubsection{Answering a question}

When answering a question, \kilin{} follows this sequence:
\begin{enumerate}

    \item A router assigns the question to one of the intents defined in the project type, either matching a predefined pattern or calling a routing language model.
    An invalid router reply falls back to the default intent.

    \item The selected intent determines how evidence is gathered.
    The retrieval mode can be \texttt{search} (using a \texttt{hybrid} or \texttt{source\_first} strategy), \texttt{document} (reading a named source within a token budget), \texttt{reuse} (reusing evidence from a related earlier turn), or \texttt{none} (skipping retrieval entirely).

    \item The intent also specifies which earlier conversation turns are included as history, using policies \texttt{none}, \texttt{recent}, or \texttt{relevant} to manage context and follow-up phrasing.

    \item The answer is generated either by the language model from the gathered evidence or produced by a dedicated tool selected for the intent.

    \item The citation numbers in the generated answer are checked against the evidence actually supplied to the model or tool.

    \item The completed turn, including its evidence and trace data, is saved in the conversation trace.

\end{enumerate}

\subsubsection{Built-in tools}

\begin{table}[t!]
\centering
\small
\caption{Built-in tools and their primary tasks.}
\label{tab:builtin-tools}
\begin{tabular}{>{\raggedright\arraybackslash}p{4.2cm} >{\raggedright\arraybackslash}p{7.3cm}}
\hline
\textbf{Tool} & \textbf{Task} \\
\hline
\texttt{assistant\_guide} & answers questions like ``What can you do for me?'' with one ready-to-send example question per request type \\
\texttt{batch\_review} & reads a whole document in parts and answers from notes taken on each part \\
\texttt{batch\_classify} & classifies multiple mentions into model-defined batches \\
\texttt{filter\_results} & filters items from an earlier answer against a follow-up question \\
\texttt{find\_fact} & finds a fact across a document or the entire corpus \\
\texttt{find\_passages} & locates relevant literal passages or specific sentences within the corpus \\
\texttt{generate\_paper\_summary} & creates a report of a paper using a Markdown template, and exports it as PDF and Markdown \\
\texttt{paper\_overview} & produces a structured overview of one paper \\
\texttt{project\_inventory} & summarizes the selected files and reports unsearchable source coverage \\
\texttt{project\_summary} & creates a report covering all documents in a project using a  Markdown template, and exports it as PDF and Markdown \\
\texttt{reference\_check} & checks a manuscript's references against the project's files and judges each citing claim against the cited paper \\
\texttt{scan\_and\_list} & counts and lists literal mentions of a term with source locations \\
\texttt{show\_source} & displays the exact source context behind an earlier answer \\
\texttt{suggest\_reference} & suggests papers from the project to cite for a statement \\
\texttt{writing\_check} & checks a document's grammar and style paragraph by paragraph and saves a report with suggested changes \\
\hline
\end{tabular}
\end{table}

Tools address tasks that a single language-model call over a limited set of retrieved chunks cannot perform reliably, such as reading every passage of a document or producing a comprehensive report.
The built-in tools are summarized in Table~\ref{tab:builtin-tools}.

Each tool implements a standard interface defined by \texttt{ToolRequest}, \texttt{ToolContext}, and \texttt{ToolResult} contracts.
The \texttt{ToolRequest} contains the user's question; the \texttt{ToolContext} supplies project information, evidence, model calls, and output; the \texttt{ToolResult} returns the answer, evidence, and metadata.
This interface lets the core integrate registered tools uniformly and provides a stable foundation to plug in new tools.

\subsubsection{Traceability and persistence}

Conversation traces are saved under \texttt{logs/traces} so conversations can be resumed and audited.
Every turn stores the question, selected intent, evidence, and answer.
With diagnostic tracing, enabled by default, the record also contains retrieval rankings, prompts, token counts, step durations, and errors.
Users can mark answers as liked or disliked; disliked answers are excluded from later context, and saved conversations can be reused within a project (\emph{project memory}), kept separate from source evidence.
The traces are also used for system testing of \kilin{}, ensuring that subsequent versions of \kilin{} do not introduce regressions.

\subsection{Customization}\label{sec:customization}

\kilin{} can be customized at three levels: per-project settings, new workflow definitions in JSON, and new tools as plugin packages.
This modular structure supports personalization and community sharing without modifying the core.

\subsubsection{Per-project settings}

Every project stores its configuration in a \texttt{profile.ini} file.
Users can adjust model selection, generation parameters, search depth, routing, and per-tool settings through the GUI or by editing \texttt{profile.ini}.
For example, a user can raise the search depth for a literature project or lower the temperature for a writing project without modifying the source code.

Furthermore, each project maintains a \texttt{templates/} folder for user-edited Markdown report templates; the core preserves user-added templates on reopening.
Generated reports are written to a separate \texttt{outputs/} folder excluded from source indexing, thus preventing generated text from contaminating the sources.

\subsubsection{New project types}

Users can add a new project type by adding the JSON file that defines it.
This file sets acceptable source files, model instructions, default models, intents, and tools. 
Importantly, project-type JSON files may select and configure registered tools but cannot load arbitrary code, preserving a clear boundary between declarative configuration and executable components.
The new project type becomes available when \kilin{} restarts.
Users can add a project type to their \kilin{} installation by using the Python API or the desktop Plugins panel.

\subsubsection{New tools as plugins}

\kilin{} supports a plugin model for tools: a tool is a Python package that exposes a \texttt{PLUGIN} descriptor with its own version and the API version it implements, a \texttt{parse\_settings} function that validates its settings, and a \texttt{run} function that accepts \texttt{ToolRequest} and \texttt{ToolContext} and returns \texttt{ToolResult}.
Built-in tools are part of the package; user tools are installed into the user plugin folder through the Python API or the Plugins panel. 
Each tool owns its implementation, validated defaults, documentation, and any resources it needs.

This design opens various possibilities.
For users, a new plugin extends existing project types without altering the core.
For developers, the standard interface defines a clear contract: a tool author implements one package, validates its settings, and documents its defaults, while the core handles registration and integration.
For the community, a tool package is a self-contained, versionable plugin that can be distributed independently, allowing researchers to contribute domain-specific operations without modifying the \kilin{} source.

\section{Illustrative examples}\label{sec:examples}

We demonstrate \kilin{} through several examples: reference checking and suggestion, questions about \kilin{}'s own code, additional tools, and retrieval benchmarks.
All runs used a MacBook Pro (Apple M4 Pro, 48~GB RAM) with the default offline models (Qwen3-Embedding-0.6B for retrieval, Qwen3-4B for routing, Qwen3-8B for answering, all quantized to 4 bits for MLX~\cite{yang2025qwen3}), and the default settings of each project type.

Methods and per-question results are in the Supplementary Information (SI); corpora, questions, scripts, and results are in the repository (SI Section~\ref{S-sec:reproduction}).

\subsection{Checking and suggesting references}
\label{sec:example-references}

\begin{figure}[t!]
\IfFileExists{fig3_references.pdf}{\includegraphics[width=\linewidth]{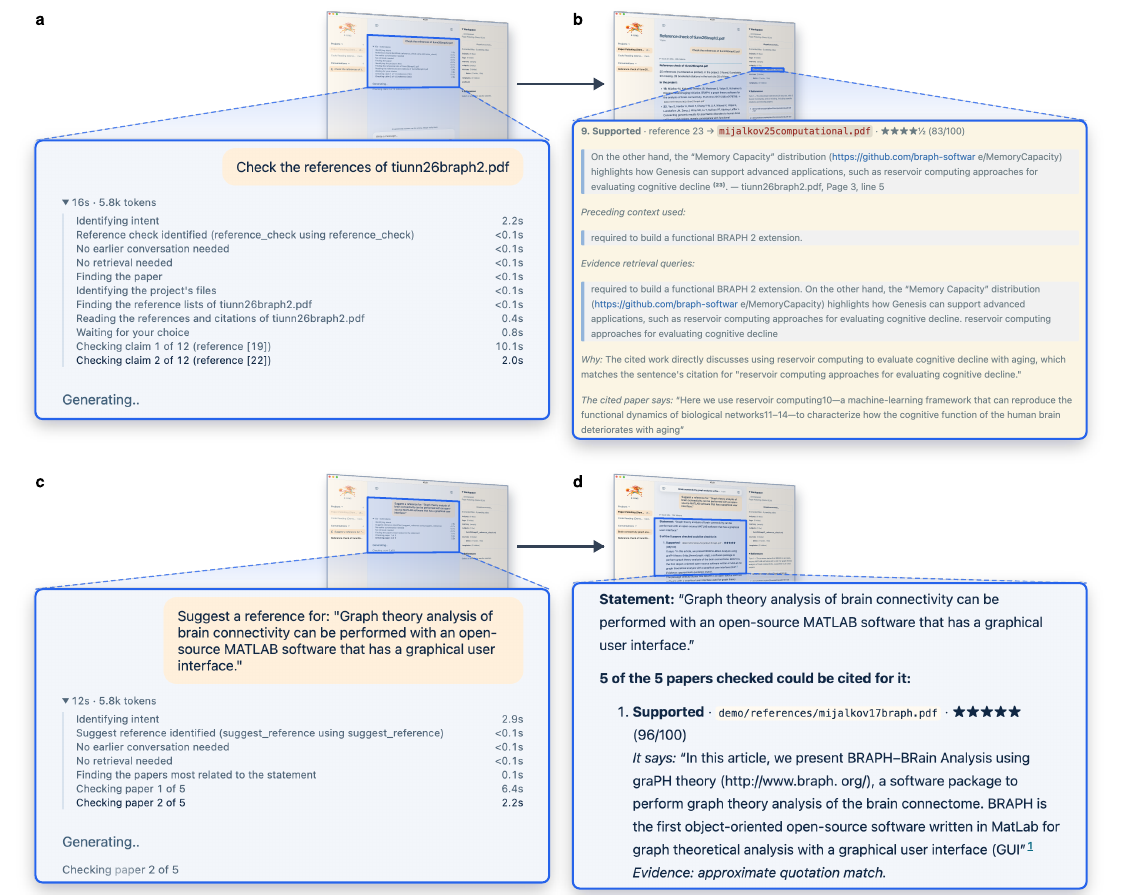}}{}
\caption{
\textbf{Reference checking and suggestion.}
\textbf{a}, The \texttt{reference\_check} request in the \kilin{} interface.
\textbf{b}, Excerpt of the generated report: a citing sentence, the verdict, the supporting quotation from the cited work, and the model's comment.
\textbf{c}, The \texttt{suggest\_reference} request.
\textbf{d}, Suggested references with their supporting passages.}
\label{fig3}
\end{figure}

\begin{table}[t]
    \centering
    \small
    \caption{
    \textbf{Reference checking and suggestion on the example article.}
    A claim is flagged when it is judged not supported or contradicted, or when no passage of the cited work matches it. Details in SI Section~\ref{S-sec:reference-results}.
    }
    \label{tab:2}
    \begin{tabular}{>{\raggedright\arraybackslash}p{8.5cm} >{\raggedleft\arraybackslash}p{3cm}}
    \hline
    References in the list / matched to project files & 25 / 9 \\
    Citation markers found / claims checked & 28 / 18 \\
    Claims flagged / of which actual errors & 3 / 1 \\
    Planted miscitations flagged: unrelated work / related work & 6 of 6 / 0 of 2 \\
    Expected work suggested first / in top 3 (13 sentences) & 12 / 13 \\
    Background statements with an acceptable first suggestion & 2 of 2 \\
    Time: first opening (creating the project) / check / one suggestion & 5.1 min / 3.3 min / 32 s \\
    \hline
    \end{tabular}
\end{table}

The first examples use a literature project containing an open-access article~\cite{tiunn2026braph}, the articles it cites that are open access (9 of 25), and one uncited article.
Creating the project took 5.1~min (mostly for writing source cards).

\subsubsection{Reference checking}

When we ask ``Check the references of tiunn26braph2.pdf'', the \texttt{reference\_check} tool is selected (Fig.~\ref{fig3}a--b).
First, it matches each reference entry to a project file (by DOI, title and author, or first page) and locates in-text citations (numeric, author--year, written-out, superscript, and \LaTeX{} cites).
Second, it judges each claim where a reference is cited against passages retrieved from the cited work and quotes the passage that supports its verdict.

For the example article (Table~\ref{tab:2}), it matched nine references to project files and listed the other 16 as missing (with search links).
It found 28 citation markers covering all 25 references, and checked the 18 claims whose cited work is in the project in 3.3~min: 11 were judged supported, 4 partly supported, and 3 not supported.
Of the three flagged claims (all not supported), on manual inspection, one was an actual error: the article cites ref.~22 for informed consent, which that paper does not mention.
The other two were false alarms: two sentences stating only that the results of a study were published, which no passage of the cited work can confirm.
In four verdicts (three supported, one partly supported), the model's quotation could not be confirmed in the cited passages; the report keeps the verdict but notes that no validated quotation supports it.

To test whether the check catches miscitations, we altered eight citation numbers in a copy of the article: six to an unrelated work in the project and two to a work on a related topic.
\kilin{} flagged all six unrelated citations, one as not supported and five as having no matching passage.
It rated the two related citations as partly supported and supported: a cited work that covers the same topic but not the specific claim can pass the check.

\subsubsection{Reference suggestion}

The \texttt{suggest\_reference} tool addresses the inverse task (Fig.~\ref{fig3}c--d): given a statement, it ranks the project's articles that support it.
We tested it for 13 statements referring to a specific software, technique, or result discussed in only one article, and 2 background statements supported by several articles (SI Table~\ref{S-tab:suggestions}).
To keep the article from being suggested for its own sentences, the cited articles were given the source role \texttt{paper} and suggestions were limited to that role.
The expected article was always suggested among the top 3 suggestions (top-1 in 12 cases) and in all cases the top-1 suggestion described the topic of the statement.

\subsection{Questions about \kilin{}'s own code}
\label{sec:example-code}

\begin{figure}[t!]
\IfFileExists{fig4_code.pdf}{\includegraphics[width=\linewidth]{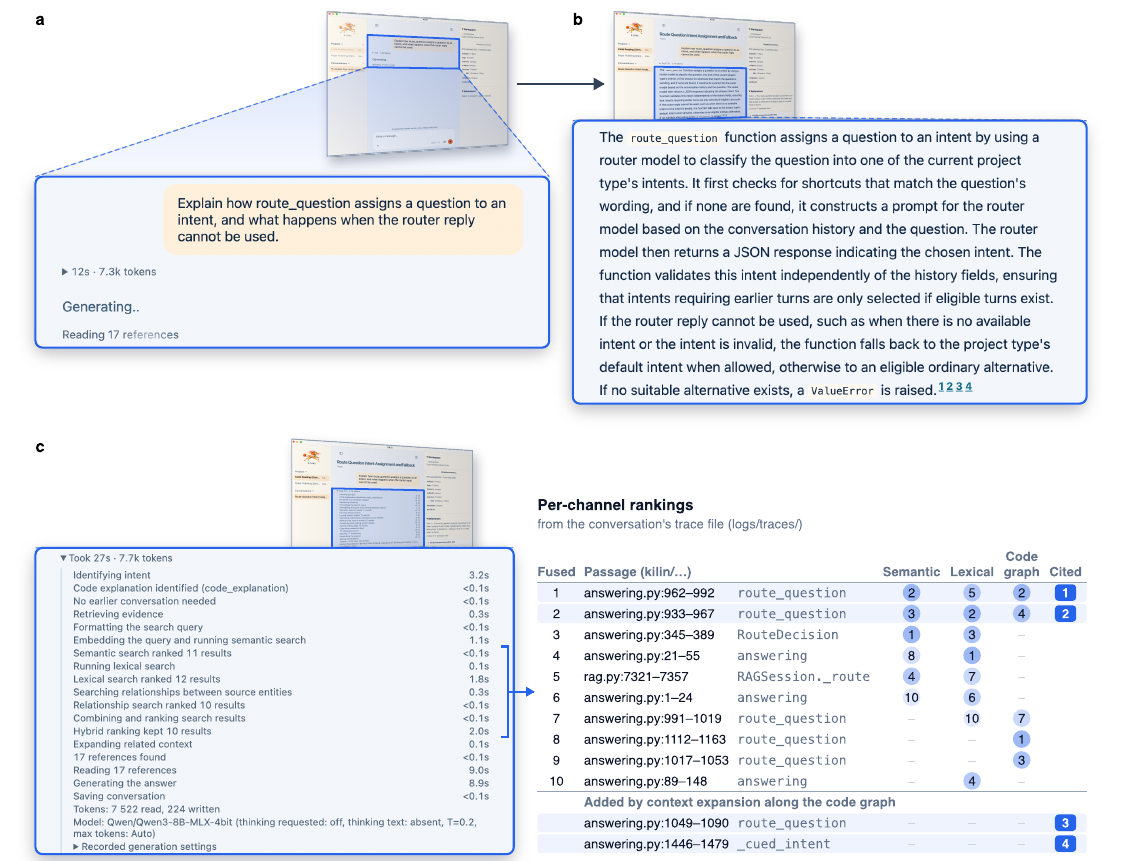}}{}
\caption{
\textbf{Questions about \kilin{}'s own code.}
\textbf{a}, A question in the \kilin{} interface.
\textbf{b}, The answer with numbered citations to source passages.
\textbf{c}, The execution trace showing the selected intent, per-channel retrieval rankings, and step timings.}
\label{fig4}
\end{figure}

\begin{table}[t]
    \centering
    \small
    \caption{
    \textbf{Answers about \kilin{}'s own code.} 
    With and without retrieval (same model, default settings). 
    ``Facts'' mean share of the listed facts stated correctly (stated 1, partly 0.5); ``core facts'' mean the main mechanism.
    ``Errors'' mean answers containing a wrong or unsupported statement.}
    \label{tab:3}
    \begin{tabular}{>{\raggedright\arraybackslash}p{7.5cm} >{\raggedleft\arraybackslash}p{2.5cm} >{\raggedleft\arraybackslash}p{1.5cm}}
    \hline
     & With retrieval & Without \\
    \hline
    Questions answered from code search & 45 of 45 & -- \\
    Reference functions in the evidence / cited & 93 / 73 of 114 & -- \\
    Core facts stated & 0.70 & 0.13 \\
    All facts stated & 0.58 & 0.07 \\
    Answers with a wrong or unsupported statement & 11 & 22 \\
    Median time per question & 31~s & 6~s \\
    \hline
    \end{tabular}
\end{table}

The second example applies \kilin{} to its own repository at the release described in this paper (v0.1.0b3, commit \texttt{401b778}).
Because this code was developed after the publication dates of the LLMs used by \kilin{}, it cannot be part of their training data, so correct answers must come from retrieval, not from general knowledge.
The \texttt{code} project type indexes 935 source files (Python, Markdown, notebooks, JSON, MATLAB, JavaScript, and HTML) into 16{,}483 passages; the code graph holds 13{,}151 entities and 85{,}179 relations.
Indexing took 19~min, and %
each answer took 30--36~s, using at most 12~GB of RAM.

We asked 45 questions about \kilin{}'s own code with and without retrieval (Fig.~\ref{fig4} and Table~\ref{tab:3}).
With retrieval, the evidence contained 93 of the 114 reference functions, the answers cited 73, and every citation pointed to a supplied passage.
Answers stated on average 70\% of the core facts relevant for each question (13\% without retrieval, where the model stated it did not know the package or described a different one).

\subsection{Other examples}
\label{sec:other-examples}

\begin{figure}[t!]
\IfFileExists{fig5_tools.pdf}{\includegraphics[width=\linewidth]{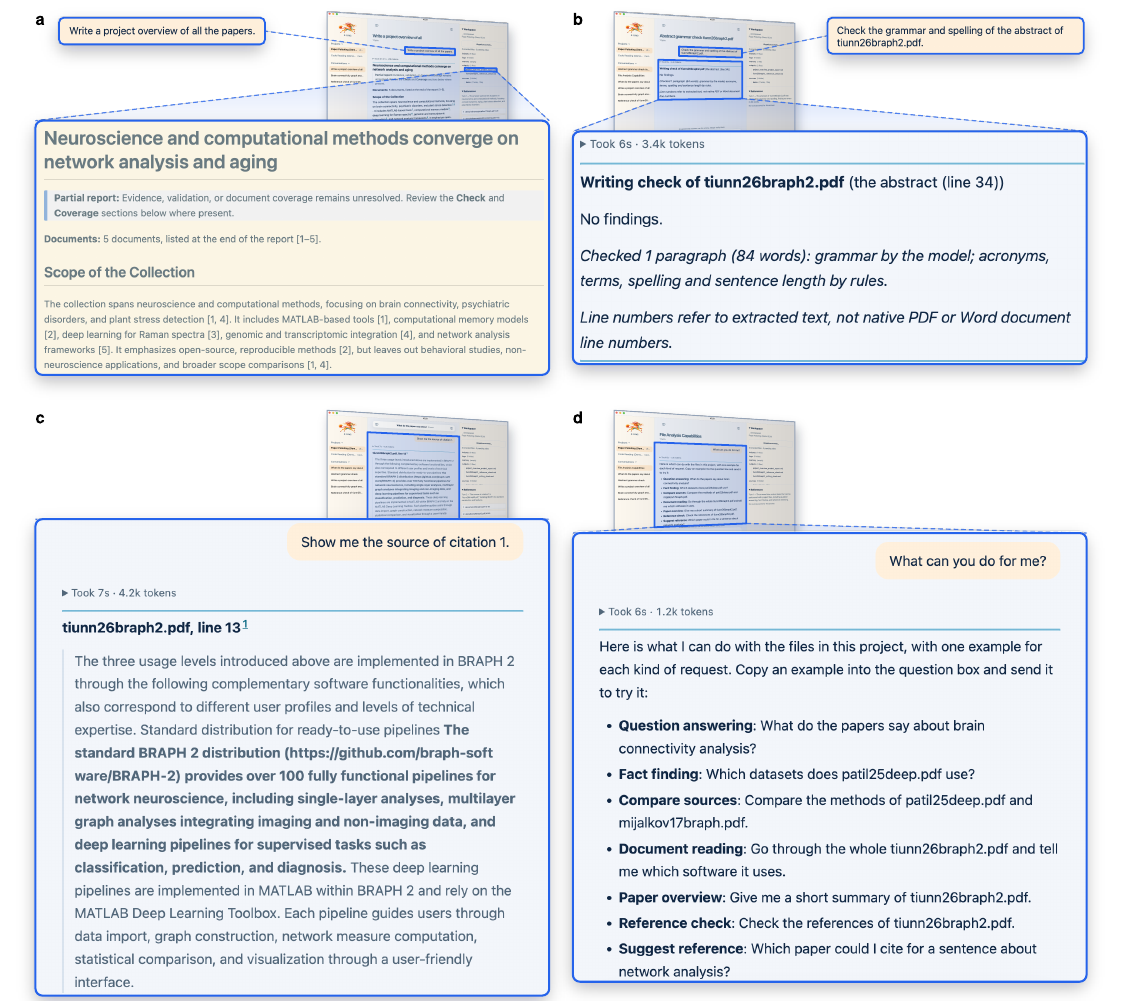}}{}
\caption{
\textbf{Additional \kilin{} tools.}
\textbf{a}, \texttt{project\_summary}.
\textbf{b}, \texttt{writing\_check}.
\textbf{c}, \texttt{show\_source}.
\textbf{d}, \texttt{assistant\_guide}.
}
\label{fig5}
\end{figure}

\kilin{} also provides several additional tools (Fig.~\ref{fig5}). 
For example, \texttt{project\_summary} writes a report covering all documents in a project following a template;
\texttt{writing\_check} checks a document's grammar and style paragraph by paragraph and saves a report;
\texttt{show\_source} displays the exact source context behind an earlier answer; 
and \texttt{assistant\_guide} answers ``What can you do for me?'' with one ready-to-send example per request type.

\subsection{Benchmarks}\label{sec:benchmarks}

\begin{table}[t]
    \centering
    \small
    \caption{
    \textbf{Retrieval benchmarks.}
    Evaluation of the effectiveness of retrieval methods on benchmarks that assess how well systems rank relevant documents or passages in the top 10 positions.
    nDCG@10 (Normalized Discounted Cumulative Gain at rank 10) measures the quality of the top-10 results by evaluating both the relevance of documents/passages and their rank positions, with a score from 0.0 to 1.0 (1.0 = ideal ordering where all relevant items rank highest).
    Whole: one index entry per document, as in the reference protocols. Passages: documents split as in a \kilin{} project (for SciFact and FiQA, each document is scored by its best passage). Fused: \kilin{}'s default ranking, which combines the channels with equal weights. Reported: range over the retrievers in~\cite{wang2025coderagbench}, or BM25 in~\cite{thakur2021beir}.
    }
    \label{tab:4}
    \begin{tabular}{>{\raggedright\arraybackslash}p{1.4cm} >{\raggedleft\arraybackslash}p{1.4cm} >{\raggedleft\arraybackslash}p{1.4cm} >{\raggedleft\arraybackslash}p{1.4cm} >{\raggedleft\arraybackslash}p{1.4cm} >{\raggedleft\arraybackslash}p{1.4cm} >{\raggedleft\arraybackslash}p{1.4cm}}
    \hline
     & Queries & Documents & Whole, & Passages, & Passages, & Reported \\
     &  &  & fused & fused & semantic &  \\
    \hline
    HumanEval & 164 & 164    & 0.99 & 0.99 & 0.96 & 0.98--1.00 \\
    MBPP      & 500 & 500    & 0.81 & 0.66 & 0.94 & 0.96--0.99 \\
    ODEX      & 201 & 34,003 & 0.14 & 0.05 & 0.07 & 0.07--0.37 \\
    DS-1000   & 513 & 34,003 & 0.26 & 0.07 & 0.09 & 0.05--0.33 \\
    SciFact   & 300 & 5,183  & 0.71 & 0.68 & 0.68 & 0.67 (BM25) \\
    FiQA      & 648 & 57,638 & 0.33 & 0.33 & 0.43 & 0.24 (BM25) \\
    \hline
    \end{tabular}
\end{table}

We ran \kilin{}'s retrieval layer, without any LLMs, on four code-retrieval tasks of CodeRAG-Bench~\cite{wang2025coderagbench} and two literature-retrieval tasks of BEIR~\cite{thakur2021beir} (Table~\ref{tab:4}).
With whole-document indexing, \kilin{}'s default ranking was within the reported range on HumanEval (0.99), ODEX (0.14), and DS-1000 (0.26), below it on MBPP (0.81 vs. 0.96--0.99), comparable to BM25 on SciFact (0.71 vs 0.67), and above it on FiQA (0.33 vs 0.24).
Splitting documents into passages lowered the scores on MBPP, ODEX, and DS-1000, while on MBPP and FiQA the semantic channel alone ranked better than the fused ranking.
We also evaluated complete answers about the code of \kilin{} and DeepTrack2~\cite{deeptrack2} (SI Section~\ref{S-sec:dogfood}).

\section{Impact}\label{sec:impact}

\kilin{} enables researchers to retain control over their data and methods by combining local execution, customizable workflows, and traceable results.
Some of the key areas of impact are described below.

\subsection{Reproducible and auditable research workflows}

Reproducibility is a fundamental requirement of scientific research, yet the steps involved in generating AI-assisted results are often difficult to reconstruct.
\kilin{} addresses this limitation by recording the model, retrieval configuration, prompts, and execution steps in a trace; a fixed random seed can also be set for generation.
This information allows researchers to repeat analyses under identical conditions and document how results are obtained.
For example, the SI demonstrates how we used traces to evaluate the code example by detailing which reference functions reached the ranking, the evidence retrieved, and the citations generated.

This traceability also enables systematic investigation of how retrieval strategies influence answer quality, how different language models perform within the same workflow, and whether errors arise during information retrieval or answer generation.

\subsection{Maintenance of research software}

Scientific software is often developed over several years and maintained by successive members of a research group.
Understanding an existing codebase can therefore be time-consuming, particularly when documentation is incomplete or the software has not yet been publicly released.
Through code-aware retrieval, \kilin{} allows researchers to identify where functions are defined, how they interact, and which modules depend on them, with direct references to the relevant source code.
By connecting software documentation with its implementation, \kilin{} can facilitate the integration of new group members and support the long-term maintenance of research software while keeping unpublished code private.

Local execution is particularly relevant when research software handles sensitive information, such as patient records or restricted datasets.
Debugging software or analyzing log files may involve information that should not be transferred to external AI services.
\kilin{} allows these materials to be analyzed locally, reducing the risks associated with external data transfer and supporting institutional data-security policies.
Users nevertheless remain responsible for access control, encryption, and the secure handling of execution traces and generated outputs.

\subsection{Confidential assistance with peer review}

Peer review involves access to confidential scientific material, including unpublished findings, research proposals, and intellectual property.
Several funding agencies and publishers have therefore introduced restrictions on the use of generative AI during peer review.
For example, the U.S. National Institutes of Health prohibits reviewers from using these tools~\cite{nih2023review}, while Elsevier instructs reviewers not to upload manuscripts into generative AI tools~\cite{elsevier2024review}.
By processing documents locally, \kilin{} addresses the specific concern of transferring confidential material to external AI providers.

Where permitted by the relevant funding agency or publisher, \kilin{} can be configured to support specific aspects of the review process.
For example, reference-checking workflows can help reviewers assess whether cited publications support the corresponding statements in a manuscript.
Other tools can assist with the organization and linguistic refinement of review reports, including grammar, clarity, and terminology consistency.
Importantly, these applications are intended to support, but not replace, the reviewer's independent scientific assessment.

To support the verification of AI-generated answers, \kilin{} can process long manuscripts in sections, generate intermediate notes linked to specific passages, and use these notes to construct an answer.
Reviewers can inspect the original passages to verify the provided information.
The execution trace also documents how the answer is generated, providing a record that can be inspected when appropriate.
Importantly, we reiterate that local execution does not exempt reviewers from the policies of funding agencies or publishers, nor does it remove their responsibility for the scientific assessment.

\subsection{Routine academic and administrative tasks}

Many academic and administrative activities involve repetitive tasks that follow standardized procedures.
These include generating structured summaries of scientific articles, retrieving specific information from document collections, and preparing meeting minutes.
Such tasks can often be reliably performed using small language models with predefined instructions and output formats.

The customizable architecture of \kilin{} allows researchers to develop tools for these activities and reuse them across projects.
By automating routine tasks locally, \kilin{} can reduce the time researchers spend on administrative and repetitive work, improve the consistency of outputs, and maintain control over potentially confidential information.

\subsection{Teaching and educational utility}

Beyond its research applications, \kilin{} provides an educational framework for understanding how generative AI systems operate.
A series of tutorial notebooks provided with the \kilin{} release introduces the main components of the framework, including local model execution, document processing, embeddings, information retrieval, conversation memory, and execution traces.
The tutorials also cover the development of customized project types and tools, concluding with a complete AI-assisted research workflow.
By making these components accessible, \kilin{} can help students and researchers develop a deeper understanding of generative AI and the skills needed to critically evaluate, customize, and extend these systems.

\kilin{} can also support teaching through project types designed for specific courses or learning objectives.
Instructors can create projects containing selected scientific literature, teaching materials, or code repositories, allowing students to interact with these resources through natural-language queries.
Execution traces can provide additional opportunities for assessment by allowing instructors to examine not only the final answers but also how students formulate questions, explore information, and verify evidence, while keeping the whole process private.
This approach can encourage a more critical and transparent use of AI in education.

\subsection{Adoption, access, and compliance}

\kilin{} is distributed under the Apache 2.0 license, making it available for academic, educational, and commercial use.
This permissive licensing allows scientists, educators, and technologists to extend the framework.
The software is provided ``as is'' without warranty.

By operating on local hardware without per-token API charges or subscription fees, \kilin{} can improve access to AI-assisted research for groups without institutional licenses for commercial AI services.
It can also facilitate the use of generative AI in educational settings where students should not be required to create accounts with commercial providers.

Local processing can also support compliance with data-protection requirements~\cite{gdpr2016}, institutional data-management policies, and, where applicable, the EU Artificial Intelligence Act~\cite{aiact2024}.
Model inference can be performed without transferring research data to an external AI provider.
The project configurations and execution traces further support transparency by documenting which models were used and how information was processed.

However, users should keep in mind that local execution alone does not guarantee data security or regulatory compliance.
Users remain responsible for implementing appropriate security measures, including disk encryption, access control, the secure handling of sensitive execution traces, and protection against prompt injection and unsafe use of model outputs.

\section{Conclusions and Outlook}\label{sec:conclusions}

\kilin{} provides an open-source framework for AI-assisted scientific research that prioritizes privacy, reproducibility, and transparency.
By running directly on the researcher's computer, it keeps sensitive data local and records project configurations, sources, and execution traces, following the FORCE principles.
Researchers can define new project types and intents through validated JSON configurations and add specialized tools through plugins.
They can therefore adapt \kilin{} to their research needs while retaining control over their data, models, and workflows.

We are currently working to extend \kilin{} beyond text-based tasks.
Our next developments will focus on multimodal language models that can process different types of input, code generation and testing within secure sandboxes, and the creation of vector graphics.

One practical limitation of running AI models locally is that they may be slower than state-of-the-art cloud-based models.
The speed of \kilin{} depends largely on the available hardware and the size of the selected models.
On a laptop (Apple M4 Pro), indexing a repository of 935 files took 19~min once, and answers took about 30~s.
For researchers working with sensitive data or seeking greater control over their workflows, slower execution may be an acceptable trade-off.
Furthermore, slower interactions may also have advantages~\cite{Park2019slow, latency}.
Researchers will spend more time formulating their questions, examining the answers, and considering the information before proceeding.
Our initial experience suggests that this slower pace may improve collaboration between researchers and AI systems by combining their complementary strengths, similar to the ``centaur'' approach in chess~\cite{Saghafian2024Effective, centaurpos2025}.
Where speed is essential, an interesting possibility is to run only the language model on more powerful hardware under the researcher's or institution's control, such as a lab server or an institutional GPU cluster, which would substantially reduce response times while documents and index remain on the researcher's machine.

The capabilities of \kilin{} will grow as language models and computing hardware improve.
As open-weight language models become more powerful and efficient, researchers can incorporate them into their existing workflows without changing the core architecture of the framework.
Furthermore, recent advances in hardware acceleration and model optimization are also making it possible to run increasingly powerful language models on personal computers and workstations~\cite{taneja2026dgxspark, apple2025mlx, amd2025lemonade}.

We also expect \kilin{} to grow through contributions from the scientific and software development communities.
Its Apache 2.0 license permits free use, modification, and commercial distribution.
Researchers and developers can create and share new project types, develop specialized tools, and integrate them with existing research software.
Since \kilin{} can be used both as a standalone application and as a software library, other scientific applications can also use its local retrieval, answer generation, and execution traces.

In the longer term, we plan to introduce voice input and output, image generation, live web search, interaction with local software, and closer integration with existing research programs.
We also plan to expand the range of tools for code analysis and the verification of scientific information.
We are also working on a project type that can help users create their own new project types.
These developments will extend the range of scientific tasks that researchers can perform with \kilin{} while retaining control over how their data are processed.

The long-term goal of \kilin{} is to change how researchers use AI in their scientific work.
We believe that researchers should be able to choose their models, control their data, define their workflows, and verify how results are generated.
These are important steps toward a more private, transparent, reproducible, and independent use of AI in science.

\section*{Acknowledgements}

I.T. acknowledges support from the KI Research Foundation Grants 2026--2027 (reg.\ no.\ 2026-03145) funded by Karolinska Institutet, and computing and storage infrastructure provided by the National Academic Infrastructure for Supercomputing in Sweden (NAISS) at UPPMAX under project sens2023024.
A.C.P and G.V. acknowledge support from Disruptive \& Sustainable Technologies for Agricultural Precision (DiSTAP), Singapore-MIT Alliance for Research and Technology (SMART), and the National Research Foundation (NRF), Prime Minister's Office, Singapore under its Campus for Research Excellence and Technological Enterprise (CREATE) programme.
S.K.M. acknowledges the Knut and Alice Wallenberg Foundation for financial support through Grant No. KAW 2023.0149.
Computations carried out by S.K.M. were enabled by NAISS, partially funded by the Swedish Research Council through grant agreement no. 2022-06725.
J.B.P. acknowledges support from the New Technologies Grant from StratNeuro (2025).
C.M. acknowledges support from grant PID2024-156712NB-I00 funded by MICIU/AEI/10.13039/501100011033 and by ``ERDF/EU'' and grant AIA2025-164165-C41 funded by MICIU/AEI/10.13039/501100011033. 
G.V. acknowledges support from the Horizon Europe ERC Consolidator Grant MAPEI (grant no. 101001267), the Göran Gustafsson Foundation for Research in Natural Sciences and Medicine, and support from NAISS.

\bibliographystyle{elsarticle-num} 
\bibliography{biblio}

\end{sloppypar}
\end{document}